\documentclass[final,6p,times,twocolumn,numbers]{elsarticle}
\journal{Physics Letters B}

\usepackage[T1]{fontenc}
\usepackage{amsmath,amssymb,bm}

\usepackage{amstext}
\usepackage{amsfonts}
\usepackage{mathrsfs}
\usepackage{cases}
\usepackage{extarrows}
\usepackage{tensor}
\usepackage{xcolor}
\usepackage{bbm,dsfont}
\usepackage{stmaryrd}
\usepackage[colorlinks=true,linkcolor=blue,citecolor=blue,urlcolor=blue]{hyperref}
\usepackage[low-sup]{subdepth}
\usepackage{verbatim}

\newcommand{\beq}{\begin{equation}}
	\newcommand{\eeq}{\end{equation}}
\newcommand{\ba}{\begin{array}}
	\newcommand{\ea}{\end{array}}
\newcommand{\baa}{\begin{array}}
	\newcommand{\eaa}{\end{array}}
\newcommand{\beqa}{\begin{eqnarray}}
	\newcommand{\eeqa}{\end{eqnarray}}
\newcommand{\beqs}{\begin{subequations}}
	\newcommand{\eeqs}{\end{subequations}}

\newcommand{\Fr}[2]{\mbox{$\frac{\,{#1}\,}{#2}$}}
\renewcommand{\rm}{\mathrm}

\newcommand{\ii}{\mathrm{i}}
\newcommand{\kappaG}{\kappa}
\newcommand{\Lag}{\mathcal{L}}
\newcommand{\Cgrav}{\mathcal{C}_{\rm{CS}}}

\newcommand{\hT}{h_{\rm{T}}}

\newcommand{\Fop}{\mathcal F}

\def\AP{A_{\rm{P}}}
\def\AT{A_{\rm{T}}}

\def\geqq{\geqslant}
\def\({\left(}
\def\){\right)}
\def\[{\left[}
\def\]{\right]}

\def\nn{\nonumber}

\def\to{\rightarrow}
\def\ito{\!\rightarrow\!}

\def\FF{\mathcal{F}}

\def\FFB{\underline{\mathbb{F}}}
\def\hP{h_{\rm{P}}^{}}

\def\htd{\tilde{h}}
\def\MM{\mathcal{M}}

\def\GG{\mathcal{G}}
\def\QQ{\mathbb{Q}}

\def\ba{\bar{a}}

\def\CC{\mathcal{C}}

\def\EE{\mathcal{E}}

\def\hbar{\bar{h}}
\def\ii{\text{i}}

\def\NN{\mathcal{N}}

\def\TT{\mathcal{T}}

\def\vt{\tilde{v}}
\def\VV{\mathcal{V}}

\def\ka{\kappa}

\def\mn{\mu\nu}

\def\ct{c_\theta^{}}

\def\ctt{c_{2\theta}^{}}
\def\cttt{c_{3\theta}^{}}

\def\hs{\hspace*{0.3mm}}

\def\hsm{\hspace*{-0.3mm}}
\def\hsmx{\hspace*{-0.5mm}}

\def\vs{\vspace*{1mm}}
\def\ssh{\hat{\tt s}}

\def\ct{c_\theta^{}}

\def\ctt{c_{2\theta}^{}}
\def\cttt{c_{3\theta}^{}}

\def\G{\mathbb{G}}
\def\PhiP{\Phi_{\rm{P}}^{}}
\def\ssh{\hat{\tt s}}

\def\std{\tilde{s}}
\def\End{\end{document}}

\RequirePackage{xcolor} %DIF PREAMBLE
\definecolor{RED}{rgb}{1,0,0} %DIF PREAMBLE
\definecolor{BLUE}{rgb}{0,0,1} %DIF PREAMBLE
\providecommand{\DIFdeltex}[1]{} %DIF PREAMBLE
\providecommand{\DIFdelFL}[1]{} %DIF PREAMBLE
\RequirePackage{listings} %DIF PREAMBLE
\lstdefinelanguage{DIFcode}{ %DIF PREAMBLE
	moredelim=[il][\color{white}\tiny]{\%DIF\ <\ }, %DIF PREAMBLE
	moredelim=[il][\sffamily\bfseries]{\%DIF\ >\ } %DIF PREAMBLE
} %DIF PREAMBLE
\lstdefinestyle{DIFverbatimstyle}{ %DIF PREAMBLE
	language=DIFcode, %DIF PREAMBLE
	basicstyle=\ttfamily, %DIF PREAMBLE
	columns=fullflexible, %DIF PREAMBLE
	keepspaces=true %DIF PREAMBLE
} %DIF PREAMBLE
\lstnewenvironment{DIFverbatim}{\lstset{style=DIFverbatimstyle}}{} %DIF PREAMBLE
\lstnewenvironment{DIFverbatim*}{\lstset{style=DIFverbatimstyle,showspaces=true}}{} %DIF PREAMBLE
\begin{document}

\begin{frontmatter}
\title{{\bf Topological Graviton Mass Generation \\
and Chern-Simons Graviton Scattering Amplitudes}}

\author[sjtu]{{\sc Hong-Xu Liu}\,}
\ead{hongxu-liu@sjtu.edu.cn}
\author[sjtu]{~~{\sc Zi-Xuan Yi}\,}
\ead{zixuanyi@sjtu.edu.cn}
\author[sjtu,tsinghua,pku]{~~{\sc Hong-Jian He}\,\corref{cor1}}
\ead{hjhe@sjtu.edu.cn}
\cortext[cor1]{Corresponding author.}
\affiliation[sjtu]{organization={Tsung-Dao Lee Institute and School of Physics and Astronomy, Shanghai Jiao Tong University}, city={Shanghai}, country={China}}
\affiliation[tsinghua]{organization={Department of Physics, Tsinghua University}, city={Beijing}, country={China}}
\affiliation[pku]{organization={Center for High Energy Physics, Peking University}, city={Beijing}, country={China}}
% (Email:\,hongxu-liu@sjtu.edu.cn,\,zixuanyi@sjtu.edu.cn,\,hjhe@sjtu.edu.cn)}

%\date{\today}

\begin{abstract}
\noindent
We study the mechanism of topological mass generation in 3d topologically massive gravity (TMG).\  
We establish a Topological Graviton Equivalence Theorem (TGRET) to uncover this mechanism.\  
We formulate TMG in Weyl-transformed variables by introducing a compensating (unphysical) 
dilaton field that decouples in unitary gauge.\ In the Weyl-transformed TMG (WTMG), the massive 
graviton has one physical degree of freedom, which will be transferred to the dilaton field
in the massless limit.\  
We present the BRST quantization of the WTMG and prove the TGRET
to all loop orders for the first time.\ The TGRET connects each $N$-point graviton scattering amplitude 
to the dilaton amplitude in the high-energy limit.\   
Using the TGRET, we prove in general 
that the $N$-point Chern-Simons graviton amplitudes
($N\!\geqq\!4$) have striking high-energy cancellations that ensure good ultraviolet behavior.\  
In particular, the four-point and five-point graviton amplitudes respectively exhibit substantial
high-energy cancellations at tree level,
$E^{12}\!\ito E^1$ and $E^{15}\!\ito E^0$, in TMG.\ 
\\[2mm]
Published in: Phys.\ Lett.\ B\,882 (2026) 140973.  
\end{abstract}

\end{frontmatter}

\section{Introduction}
\label{sec:1}

Gauge bosons and gravitons in three-dimensional (3d) spacetime 
acquire topological masses from the gauge-invariant 
Chern-Simons terms\,\cite{Deser:1981wh}\cite{Deser:1982vy}, 
without invoking the conventional Higgs mechanism\,\cite{Higgs}.\  
It is known that in 3d topologically massive gravity (TMG)\,\cite{Deser:1981wh}\cite{Deser:1982vy}
the massive graviton has one physical degree of freedom, 
whereas the massless graviton in the pure 3d Einstein gravity 
has no propagating physical degree of freedom\,\cite{Witten:1988hc}\cite{Carlip:book}\cite{Hinterbichler:2011tt}.\ 
Thus the conventional TMG does not have a smooth massless limit 
to ensure the conservation of physical degree of freedom of massive gravitons.\
Moreover, it was found that such topological mass generation somehow controls
the ultraviolet (UV) behaviors of massive graviton scattering amplitudes
with unexpectedly large high-energy cancellations\,\cite{Hang:2021oso}\cite{Hang:2023fkk}.\ 
Hence, it is really intriguing and highly challenging 
to understand the mechanism of topological graviton mass-generation 
in the 3d TMG.\ 

\vs 
 
In contrast, a gauge boson in the 3d topologically massive QED (TMQED) 
or the topologically massive Yang-Mills (TMYM) theory also 
has one physical degree of freedom, and it is conserved in the massless limit.\ 
Consequently, the high-energy behavior of massive gauge-boson 
scattering amplitudes 
in the TMQED or TMYM theory is controlled 
by a Topological Gauge-boson Equivalence Theorem 
(TGAET)\,\cite{Hang:2021oso}\cite{Hang:2023fkk}.\  
The TGAET connects $N$-point scattering amplitudes of 
physical massive gauge bosons ($\AP$) to the corresponding amplitudes 
of transverse gauge bosons ($\AT$), 
and uncovers large high-energy cancellations $E^4\hsm\ito E^{4-N}$\!
($N\hsm\!\geqq\!4$) at tree level for the TMYM theory \cite{Hang:2021oso}\cite{Hang:2023fkk}.\ 
The TGAET formulates the topological 
mass generation of 3d gauge bosons at the $S$-matrix level.\  
This differs from the conventional Higgs mechanism 
of the 4d Standard Model (SM) and its electroweak equivalence theorem\,(ET)\,\cite{4d-ET}   
because topological mass generation does not invoke any physical Higgs boson
to unitarize gauge-boson scattering amplitudes.\ 
Nevertheless, despite their nonzero mass, 
the $N$-point gauge-boson scattering amplitudes of the TMYM theory 
scale as $E^{4-N}\!$ ($N\!\!\geqq\!4$) 
in the high-energy limit, whose UV behavior is as good as 
that of the 4d massless gluon amplitudes of QCD.  

\vs 

In the 3d TMG theory, the four-point graviton scattering amplitude 
was found\,\cite{Hang:2021oso}\cite{Hang:2023fkk}
to have even more striking high-energy cancellations at tree level, $E^{12}\!\!\ito\! E^1$, 
which are hard to understand.\  This raises the question of what enforces
such striking high-energy cancellations and whether a Topological Graviton Equivalence Theorem
(TGRET) can be established to uncover the mechanism 
of topological graviton mass-generation at the $S$-matrix level 
and to prove in general such substantial high-energy cancellations.\ 
For this, we formulate Weyl-transformed TMG (WTMG) 
by introducing a compensating 
(unphysical) dilaton field and perform its 
Becchi-Rouet-Stora-Tyutin (BRST) quantization.\ 
We construct a family of Lorentz-covariant gauges 
with two gauge-fixing parameters $(\xi,\,\zeta)$, including
Feynman gauge ($\xi\!=\!\zeta\!=\!1$), Landau gauge
($\xi\!=\!\zeta\!=\!0$), and unitary gauge 
($\zeta\!=\!\infty$, corresponding to the conventional
TMG theory without dilaton\,\cite{Deser:1981wh}\cite{Deser:1982vy}).\
We demonstrate that the WTMG formulation conserves the physical degree of freedom
of the massive graviton in the massless limit:
\beq
\label{eq:1h+0phi=0h+1phi}
\begin{gathered}
1\,[h_{\mn}^{}] + 0\,[\phi{\hs}]
\xLongrightarrow{\rm{Massless\,Limit~}}
0\,[h_{\mn}^{}] + 1\,[\phi{\hs}]\,,
\end{gathered}
\eeq 
where the left-hand-side (LHS) contains the physical graviton $h_{\mn}^{}$ 
(with 1 physical degree of freedom) and the unphysical dilaton $\phi$ 
(with 0 physical degree of freedom) in the WTMG, and the right-hand-side (RHS)
corresponds to the massless Einstein gravity with unphysical graviton 
(having 0 physical degree of freedom)
plus a physical scalar dilaton (having 1 physical degree of freedom).\ 
Using this Lorentz-covariant gauge-fixing and BRST quantization, 
we establish a general TGRET in the 
3d WTMG that connects the graviton scattering amplitude 
to the corresponding dilaton scattering amplitude 
in the high-energy limit.\  
We compute the four-point graviton and dilaton 
scattering amplitudes, and explicitly demonstrate 
the TGRET and the substantial high-energy cancellations 
of the graviton amplitudes.\  
With the extended massive double-copy approach, 
we construct the three- and four-point graviton (dilaton)
scattering amplitudes of the WTMG theory 
from the gauge-boson (adjoint-scalar) amplitudes 
of the TMYM (TMYM-Scalar) theory.

\section{Formulation of WTMG and its BRST Quantization}
\label{sec:2}

The TMG Lagrangian takes the following form\,\cite{Deser:1981wh}:
{%\small 
\beqs 
\begin{align}
\Lag_{\rm{TMG}}^{} & =\frac{1}{\,\kappaG^2\,}\!
\left[-\sqrt{-g}\,R+\frac{1}{2\tilde m}\Cgrav(g)\right]\hsm,
\label{eq:tmg}
\\
\Cgrav(g) &=
\epsilon^{\mu\nu\rho}\Gamma^{\alpha}_{~\hs\rho\beta}
\(\partial_\mu\Gamma^{\beta}_{~\hs\alpha\nu}
\!+\!\frac{2}{\,3\,}
\Gamma^{\beta}_{~\hs\mu\gamma}\Gamma^{\gamma}_{~\hs\nu\alpha}\)
\hsm,
\label{eq:cgrav}
\end{align}
\eeqs 
}
where the topological graviton mass is 
$m\!=\!|\tilde m|$.\   
The gravitational Chern-Simons term \eqref{eq:cgrav}
is conformally invariant.\  
We reparametrize the metric tensor as follows:
\begin{equation}
g_{\mn}^{}=\bar g_{\mn}^{}e^{-\kappaG\phi}\,,
\qquad
\bar g_{\mu\nu}=\eta_{\mu\nu}+\kappa\hs\bar h_{\mu\nu}\,.
\label{eq:weyl}
\end{equation}
Substituting Eq.\eqref{eq:weyl} into Eq.\eqref{eq:tmg}, 
we derive the following:
\beq
\hspace*{-3mm}
\Lag_{\rm{WTMG}}^{}\hsmx =-\frac{1}{\,\kappa^2\,}\hsm 
\left[\!\!\sqrt{-\bar g\,}\,e^{-\kappa\hs\phi/2}\!
\(R \hsm +\hsmx \frac{\,\kappaG^2\hs}{2}\bar g_{\mu\nu}
\partial^\mu\phi\,\partial^\nu\phi\)
\hsmx -\hsmx 
\frac{~\Cgrav(\bar g)~}{\,2\hs\tilde m\,}\!\right] 
\hsmx,
\label{eq:wtmg}
\eeq 
where conformal invariance leaves the Chern-Simons term unchanged apart from replacing
$g_{\mn}^{}$ by $\bar g_{\mn}^{}\hs$, and 
the Einstein-Hilbert term induces the dilaton kinetic term and interaction terms.\  
We note that the WTMG action \eqref{eq:wtmg} contains pure
dilaton self-interactions of the schematic form $\phi^n(\partial\phi)^2$.\  
These pure-dilaton interactions make no net contribution to the on-shell pure-dilaton amplitudes,
because a proper local field redefinition can map the pure-dilaton sector to a
free scalar kinetic term\,\cite{Liu:2025wtmg}.\ 
We find that the leading dilaton amplitudes are instead generated by
graviton-exchange through the $\phi\phi h$ and related vertices.

In addition to the diffeomorphism invariance, Eq.\eqref{eq:wtmg} 
has the reparametrization-induced local Weyl redundancy: 
\begin{equation}
\phi\to\phi+\omega(x)\,,
\qquad
\bar g_{\mn}^{}\to e^{\kappa\hs\omega(x)}\bar g_{\mu\nu}\,.
\label{eq:weylred}
\end{equation}
For notational simplicity, we will suppress the bar 
on $h_{\mn}^{}$ hereafter, unless specified otherwise.\ 
We choose the following Lorentz-covariant gauge-fixing terms:
\beqs 
\label{eq:gaugefix}
\begin{align}
&
\mathcal{L}_{\rm{GF}}^{} = 
\frac{1}{\,2\hs\xi\,}\!
\(\mathcal{F}_{\rm{1}}^{\mu}\)^2
\!+\! \frac{1}{\,2\hs\zeta\,}\hsm
\(\mathcal{F}_{2}^{\mu}\)^2,
\\
&
\Fop_1^\mu=\partial_\nu^{} h^{\mn}
\hsm\!-\! \frac{1}{\hs 2\hs}\partial^\mu(h\!-\!\xi\hs\phi)\hs,
~~~~
\Fop_2^\mu =\frac{1}{\hs 2\hs}\partial^\mu
(h\!-\!\zeta\hs\phi) \hs. 
\end{align}
\eeqs 
The second gauge-fixing function $\FF_2^{\mu}$ constrains 
the redundant combination $(h\!-\!\zeta\phi)\hs$.\ 
It is required 
because the reparametrization \eqref{eq:weyl} separates 
the dilaton $\phi$ from the original metric tensor $g_{\mn}^{}\hs$, 
and thus the trace $h$ and the compensator $\phi$ 
describe gauge redundancy.\
Varying the gauge-fixing parameter $\zeta$ can interpolate between a covariant description (including $\phi$) 
and the unitary description (with $\phi$ removed).

\vs 

Then, we perform the BRST %(Becchi--Rouet--Stora--Tyutin)
quantization and derive the 
Faddeev-Popov matrix $\MM_{\rm{FP}}^{}$ for ghost fields 
$(c^{\mu}\hsm ,\hs b)\hs$:
\beqs
\begin{align}
\label{eq:M_FP(c,b)} 
& \MM_{\rm{FP}}^{}\hs\binom{c^\nu} {b}
=\binom{\ssh\Fop_1^\mu}{Y\ssh\hs\GG_2^{}\,}\,, 
\\
\label{eq:fpweighted}
& \GG_2^{} \hsm =h\!-\!\zeta\hs\phi\hs,
\hspace*{4mm}
\Fop_2^\mu \hsm =\hsm \frac{1}{\hs 2\hs}\partial^\mu\GG_2\hs,
\hspace*{4mm}
Y\!=-\frac{1}{\hs 4\hs}\Box \,.
\hspace*{4mm}
\end{align}
\eeqs 
The operator $Y$ affects the scalar row only through a field-independent factor.\  
For the linearized part of $\MM_{\rm{FP}}^{}$, the scalar Schur complement 
is $(4\hsm -\hsm\xi\hsm -\hsm\zeta)\hs Y$, 
so the gauge choices with 
$\xi +\zeta\!\neq\hsm 4\,$ have no scalar zero-mode 
in the gauge-fixed function space 
where $Y$ is invertible.\ 
Thus, both the Landau gauge ($\xi\!=\!\zeta\!=\!0$) 
and the Feynman gauge ($\xi\!=\!\zeta\!=\!1$) are nonsingular.\ 
Then, we derive the following Faddeev-Popov ghost Lagrangian:
\beq 
\mathcal{L}_{\rm{FP}}^{} =
-\big(\bar{c}_{\mu}^{}\ssh\hs\FF_1^{\mu} 
\hsm +\bar{b}\hs Y\hs\ssh\hs\GG_2^{} \big) \hs.
\eeq 
It can be proved that the quantized action,
\beq 
S_Q^{} = S_{\rm{WTMG}}^{}+S_{\rm{GF}}^{} + S_{\rm{FP}}^{}\,,
\eeq
is BRST-invariant.\   
By introducing auxiliary fields $B^\mu$ and $B$ 
(\`{a} la Nakanishi-Lautrup\,\cite{Nakanishi:1966}), 
we can express the action of the gauge-fixing 
and ghost sector in the form,
$S_{\rm{GF}}^{}\!+ S_{\rm{FP}}^{}\!=\!\ssh\Psi\hs$, 
which has manifest BRST-invariance due to the nilpotency condition $\ssh^2\!\!=\! 0\,$.\
Hence, $\ssh S_{\!\!Q}^{}\!\!=\!0$ holds off-shell.\  
Details of the BRST quantization for the WTMG are given 
in the companion paper\,\cite{Liu:2025wtmg}.\

\vs

With the Lorentz-covariant gauge fixing \eqref{eq:gaugefix}, 
we derive the graviton and dilaton propagators 
with the following high-energy behaviors in Landau gauge:
\begin{equation}
D_h^{\rm L}(p)=O\hsm\(\!\frac{m}{\,p^3\,}\!\)
+\hsm O\hsm\(\!\frac{m^2}{\,p^4\,}\!\), \hspace*{4mm}
D_\phi^{\rm L}(p)=-\frac{\ii}{\,p^2\,}\hs,
\label{eq:landauprop}
\end{equation}
where the precise propagator formulas are given in the companion paper\,\cite{Liu:2025wtmg}.\ 
The leading term $O(m/p^3)$ of $D_h^{\rm L}(p)$ arises from the gravitational Chern-Simons term 
and is more severely suppressed than the $1/p^2$ behavior of the unitary-gauge graviton propagator.\  
For each internal graviton line in Landau gauge, we can split the numerator mass factor
$m\!=\!(\sqrt{m\,})^2$ of the leading term $O(m/p^3)$ into the two attached vertices.\ 
The resultant vertex coupling coefficient $\kappa\sqrt{m\,}$
is dimensionless and thus makes the WTMG theory renormalizable 
by counting its superficial divergence.

\vs 

Next, we consider the WTMG coupled to a physical real scalar field  
$\psi$ with mass $m_{s}^{}$\,.\  
Thus, we can write the Lagrangian of the 
WTMG-Scalar (WTMGS) theory in the following form:
%
%{
\begin{equation}
\label{eq:L-WTMGS}
\begin{aligned}
\hspace*{-3mm}
\Lag_{\rm{WTMGS}}^{} ={}& \Lag_{\rm{WTMG}}^{}
-\sqrt{-\bar{g}\,}e^{-3\hs\kappa\hs\phi/2}
\\
&\times\left[\!
\frac{~e^{\kappa\hs\phi}}{2}\bar g_{\mu\nu}\partial^\mu\hsm\psi\partial^\nu\hsm\psi
\!+\!\frac{\hs m_s^2\hs}{2}\psi^2
\!+\!\frac{\hs m_s^2\kappaG^2\hs}{4!}\psi^4
\right] .
\end{aligned}
\end{equation}
%}
%
%\hspace*{-4mm}
The quartic scalar term is super-renormalizable in 3d spacetime and is needed
to realize the double copy of scalar amplitudes.\  In unitary gauge, the 
Lagrangian \eqref{eq:L-WTMGS} reduces to the conventional TMG-scalar theory
(which couples TMG to the scalar field), 
whereas in Landau gauge the same physical
four-scalar amplitude receives both graviton- and dilaton-exchange contributions.\ 
% For the leading double-copy check below one sets $m_\psi=m$.
Using proper field redefinitions for the scalar fields $(\phi,\psi)$,
we can prove\,\cite{Liu:2025wtmg} that 
the $N$-point scattering amplitudes of dilatons and 
of physical scalar bosons are equal at the leading order (LO) 
of high-energy expansion: 
\begin{equation}
\MM_0^{}[N\phi]=\MM_0^{}[N\psi]\hs ,
\label{eq:scalarEquivN}
\end{equation}
which is independent of the scalar mass $m_s^{}\hs$.

\section[Formulation of Topological Graviton Equivalence Theorem]{Formulation of Topological Graviton Equivalence Theorem}
\label{sec:3}

With the gauge-fixing terms of Eq.\eqref{eq:gaugefix} and using the BRST symmetry,
we derive a Slavnov-Taylor-type identity for the Green's function
with $N$ external lines of ${\FF}_{2}^{}\hs$, 
\begin{equation}
\label{eq:F2-GID}
{\G} \big[\FF_2^{}(p_1^{}),\FF_2^{}(p_2^{}),
\cdots \!,\FF_2^{}(p_N^{}), \PhiP \big] = 0 \,,
\end{equation}
where $\FF_2^{}(p)\hsm =\hsm h(p)\hsm -\hsm\xi\hs\phi(p)$ and
the symbol $\PhiP$ collectively denotes any additional on-shell 
physical fields
after the Lehmann-Symanzik-Zimmermann (LSZ) reduction.\
We set $\xi\hsm =\hsm\zeta$ hereafter for simplicity.\ 
Then, we apply LSZ reduction to each external line ${\FF}_{2}^{}$ and 
derive the following amputated $S$-matrix identity:
\begin{equation}
\label{eq:F2-MID2}
\MM \big[\FFB_2^{}(p_1^{}),\FFB_2^{}(p_2^{}),
\cdots \!,\FFB_2^{}(p_N^{}), \PhiP \big] = 0 \,, 
\end{equation}
where each external momentum is on-shell ($p_j^2\!=\!-m^2$) 
and $\FFB_2^{}$ is given by
\beqs
\label{eq:F2b}
\begin{align}
\label{eq:F2b1}
\FFB_2^{} & = \hP\!-\hsm \Fr{1}{\hs 2\hs}
\big(\hat{C}\hs \phi  + \htd_v^{}\big)
= \hP \! -\hsm \QQ\,,
\\
\label{eq:F2b2}
\QQ & = \Fr{1}{\hs 2\hs}
\big(\hat{C}\hs \phi + \htd_v^{}\big) \,,
\end{align}
\eeqs
with a loop-induced modification factor $\hat{C}\!=\!1\!+\!O(\rm{loop})$.\ 
In the above, $\htd_v^{}\!=\!\vt^{\,\mn}h_{\mn}^{}$ with $\vt^{\mn}\!=\!O(m/E)$.\ 
The details of the above derivations are provided in Ref.\,\cite{Liu:2025wtmg}.\ 
Using Eq.\eqref{eq:F2-MID2} and the relation 
$\QQ\!=\!\hP \hsm -\hs\FFB_2^{}\hs$,
we compute the amplitude $\MM[\QQ(p_1^{}),\cdots\!,\PhiP]$ and derive the following
TGRET identity:
\begin{align}
\hspace*{-2mm}
\label{eq:TGET-ID}
\MM[\hP(p_1^{}),\cdots\!,\hP(p_N^{}),\PhiP ] =
\MM[\QQ(p_1^{}),\cdots\!,\QQ(p_N^{}),\PhiP ]
\hs.
\end{align}
Finally, making the high-energy expansion, 
we can derive the TGRET as follows:
%{\small 
%
\begin{align}
\label{eq:TGRET}
& {\MM}\hs\big[\hP(p_1^{}),\cdots\!,\hP(p_N^{}), \PhiP\big]
\nn\\
& %\hspace*{3mm}
= \(\!\Fr{1}{2}\!\)^{\!N}\!\!C_{\rm{mod}}^{}{\MM}\hs 
\big[\phi(p_{1}),\cdots\!,\phi(p_N^{}), \PhiP\big]
\!+ {O}\(\hsm\frac{m}{\hs E\,}\!\) ,
\end{align}
%}
%
where each external graviton is put on-shell and the momentum of the corresponding
external dilaton obeys the same condition 
($p_j^2\hsm\!=\hsm\!-m^2$).\ 
In the above, the modification factor
$C_{\rm{mod}}^{}\!\!=\!\hat{C}^N 
\!\!=\!\!1\!+\! O(\rm{loop})\hs$
arises from loop corrections.\
The residual term $O(m/E)$ 
collects the scattering amplitudes 
containing at least one external  
$\htd_v^{}$ line which is suppressed by 
$\vt^{\,\mn}\!\!=\hsm\!O(m/\hsm E)$ 
in the high-energy limit.\ 
The LHS of Eq.\eqref{eq:TGRET}
is the scattering amplitude with 
$N$ external physical gravitons and is gauge-independent,
and may be computed in any gauge, including the unitary gauge
and Landau gauge.\  The RHS of Eq.\eqref{eq:TGRET}  
is dominated by the corresponding dilaton scattering amplitude,
which is computed in a gauge other than the unitary gauge 
and is equal to the graviton scattering amplitude 
on the LHS (up to the overall factors)
at the leading order in the high-energy expansion.\

\vs

The TGRET \eqref{eq:TGRET} has important implications.\
First, 
it provides an $S$-matrix formulation  
of topological graviton mass generation
and connects the massive-graviton degree of freedom to the dilaton channel.\
For the TGRET, taking the limit $m/E\ito 0$ means 
$E\hsm\ito\hsm\infty$ with fixed nonzero $m\hs$.\ 
The strict massless limit $m\ito 0\hs$ should not be taken here 
because the leading-order four-point graviton amplitude is proportional
to the graviton mass $m$ and thus Eq.\eqref{eq:TGRET} becomes trivial ($\hs 0\!=\!0\hs$)
in the massless limit (cf.\ Sec.\,\ref{sec:5}).\
Second, 
the TGRET differs essentially from the TGAET of the TMYM theory.\
The latter relates a physical massive gauge boson $\AP$ 
to the transverse state $\AT$ \cite{Hang:2021oso}\cite{Hang:2023fkk},
whereas the TGRET connects the massive graviton $\hP$ 
to a compensating dilaton $\phi\hs$.\ 
Hence, the TGRET is {\it not} a naive ``square'' or ``double copy'' 
of the TGAET,
in contrast to the Kaluza-Klein Gauge-boson ET (KK-GAET) 
and the KK Graviton ET (KK-GRET)
of the compactified gauge and gravity theories\,\cite{KK-GAET}\cite{KK-GRET}.\ 
Third, it proves in general that the UV behavior 
of each $N$-point graviton scattering amplitude is controlled 
by the corresponding scalar dilaton scattering amplitude 
and thus uncovers the mechanism of nontrivial 
high-energy cancellations 
in the graviton amplitude (cf.\ Sec.\,\ref{sec:4}).\  
Fourth, 
the TGRET greatly simplifies the extraction of leading high-energy 
behavior of each physical graviton scattering amplitude by computing 
instead the corresponding scalar dilaton scattering amplitude, 
thereby avoiding the direct tensor calculation 
obscured by the substantial high-energy cancellations.

\section{TGRET and Mechanism of Energy Cancellations}
\label{sec:4}

To systematically analyze the high-energy cancellations, we develop a generalized gravitational 
power counting method for the WTMG.\   
Consider a Feynman diagram having 
$\VV_{\!j}^{}$ vertices of type $j$ 
(with $d_j$ derivatives,
$\bar b_j$ internal graviton lines, and
$f_j$ fermion lines attached to each type-$j$ vertex), 
and $L$ loops, where the total number of vertices is given by
$\VV\!=\!\sum_j\!\VV_{\!j}^{}\hs$.\
For Landau gauge and unitary gauge, 
we derive the following leading 
energy-power counting rules respectively:
{\small 
\beqs 
\label{eq:pcgeneral}
\begin{align}
\hspace*{-3.5mm}	
D_{\rm E}^{\rm{L}} 
& =  (2\hs\EE_{\hP}\!\!\!-\hsm\EE_v)\!+\!2\hs (1\!-\!\VV)
\!+\!\!\sum_j\hsm\!\VV_{\!j}^{}
\(d_j\!-\!\Fr{1}{2}\bar b_j\!+\!\Fr{1}{2}f_j\) 
\hsm +\hsm L\,,
\label{eq:PC-E-Landau}
\\
\hspace*{-3.5mm}	
D_{\rm E}^{\rm{U}} 
& = (2\hs\EE_{\hP}\!\!\!-\hsm\EE_v)\!+\!2\hs (1\!-\!\VV)
\!+\!\!\sum_j\hsm\!\VV_{\!j}^{}
\(d_j\!+\!\Fr{1}{2}f_j\) +L\,,
\label{eq:PC-E-Unitary}
\end{align}
\eeqs }%
where $\EE_{\hP}\!$ counts the number of external physical gravitons (each with a
polarization tensor scaling as $E^2$) and $\EE_v$ counts the number of external
$\htd_v^{} \,(=\hsm\!\vt^{\,\mu\nu}h_{\mu\nu}^{})$ states
[with $\vt^{\,\mn}\!\!=\hsm\!O(m/E)$].\  
In Eq.\eqref{eq:PC-E-Landau}, term $-\bar b_j/2$ follows from the leading behavior $O(m/p^3)$
of the Landau-gauge propagator \eqref{eq:landauprop}, 
where the numerator factor $m\!=\!(\sqrt{m\,})^2$ of each internal graviton line 
can be split into the effective coupling of the two vertices attached to it.\  
In unitary gauge, the graviton propagator scales as $O(1/p^2)$, 
so this term $-\bar b_j/2$ is absent in Eq.\eqref{eq:PC-E-Unitary}.\ 
The above power counting rules are derived 
in the companion paper\,\cite{Liu:2025wtmg}.\ 

\vs 

Thus, we can derive the leading energy dependence of a given Feynman diagram contributing 
to the $N$-point graviton scattering amplitude, 
%
%\beqs 
%\label{eq:PCE-Nh-Nphi}
\begin{align}
& D_{{\rm E}}^{\rm{L}}[N\hP]=2N\!+\hsm 3\hs ,
\quad~
D_{{\rm E}(0)}^{\rm{U}}[N\hP]=3N\hs, 
\label{eq:pcGraviton} 
\end{align}
and the leading energy dependence of a given Feynman diagram contributing to the $N$-point 
dilaton scattering amplitude, 
\begin{align}
& D_{\rm{E}}^{\rm{L}}[N\phi] =
\begin{cases}
3\!-\!\frac{\,N\hs}{2}, &~~ (N~\rm{even})\,,
\\[1mm]
\frac{\,5\,-\,N\hs}{2}, &~~ (N~\rm{odd})\,. 
\end{cases}
\label{eq:pcDilaton}
\end{align}
%\eeqs 
%
In the above, the Landau-gauge formulas ($D_{{\rm E}}^{\rm{L}}$) hold at all loop orders 
and the unitary-gauge formula $D_{{\rm E}(0)}^{\rm{U}}$ holds at tree level.\ 
In Eq.\eqref{eq:pcGraviton}, the leading $E$-dependence of the graviton amplitude
arises from the Chern-Simons-induced $h^3$ vertices containing 3 derivatives.\  
On the other hand, for an $N$-point $L$-loop 
dilaton scattering diagram with $N\hsm\!=\!2n\,$,
the leading $E$-dependence arises 
from the case of having $n$ $(\phi\phi h)$ vertices 
and $(n\hsm +\!2L\!-\!2)$ Chern-Simons-induced $h^3$ vertices, 
whereas for the $N\!\!=\hsm\!2n\!+\!1$ case,
the leading $E$-dependence is given by the diagram containing $n$ $(\phi\phi h)$ vertices, 
one $\phi hh$ vertex, and $(n\!+\!2L\!-\!2)$ 
Chern-Simons-induced $h^3$ vertices.\  
Thus, we derive the leading $E$-dependence 
of the $N$-point dilaton amplitude
as in Eq.\eqref{eq:pcDilaton}.\ 
The explicit $L$ dependence cancels upon substitution into Eq.\eqref{eq:PC-E-Landau}.\ 
For the $E$-dependence of graviton amplitudes in Eq.\eqref{eq:pcGraviton}, we see that the difference is positive
for $N\!\geqq\!4$, namely, 
$D_{{\rm E}(0)}^{\rm{U}}\hsm\!-\!D_{{\rm E}(0)}^{\rm{L}}
\!=\!N\!-\!3\!>\!0\hs$,
and increases linearly with $N\hs$.\ 
This is because the Landau-gauge graviton propagator 
\eqref{eq:landauprop} 
has better high-energy behavior of $O(m/p^3)$ 
than that of the unitary-gauge 
graviton propagator which scales like $O(1/p^2)\hs$.\  

\vs 

With the power counting results \eqref{eq:pcGraviton}-\eqref{eq:pcDilaton} 
and applying the TGRET \eqref{eq:TGRET}, 
we predict the high-energy power cancellations 
for the general $N$-point graviton scattering amplitude,
$\Delta D_{\rm L}^{}\!\!
=D_{\rm E}^{\rm L}[N\hP]\hsm -\!D_{\rm E}^{\rm L}[N\phi]$
and 
$\Delta D_{\rm U}^{}\!=D_{{\rm E}(0)}^{\rm U}[N\hP]
\!-\hsm D_{{\rm E}(0)}^{\rm L}[N\phi]$,
which are given as follows: 
%  
%{\small 
\begin{subequations}
\label{eq:cancellationN}
\begin{align}
\Delta D_{\rm L}^{} &=
\begin{cases}
\frac{5}{2}N, & (N~\rm{even}),
\\
\frac{1}{2}(5N\!+\hsm 1),~~ & (N~\rm{odd}),
\end{cases}
\label{eq:cancellationLandau}
\\
\Delta D_{\rm U}^{} & =
\begin{cases}
\frac{7}{2}N\!-\hsm 3, & (N~\rm{even}),
\\
\frac{1}{2}(7N\!-\hsm 5),~~ & (N~\rm{odd}),
\end{cases}
\label{eq:cancellationUnitary}
\end{align}
\end{subequations}
%}
%\hspace*{-2.3mm}
%
where $\Delta D_{\rm{L}}^{}\!\!$ ($\Delta D_{\rm{U}}^{}$) 
denotes the canceled energy powers in Landau (unitary) gauge
and it holds to all loop orders (at tree level).\ 
Eq.\eqref{eq:cancellationN} shows that 
in each case the high-energy power cancellation grows linearly 
with the number of external gravitons.\ 
In particular, the four-point ($N\!\!=\hsm\!4$) graviton scattering amplitude 
exhibits striking high-energy cancellations   
$E^{11}\!\!\ito\! E^1$ in Landau gauge and $E^{12}\!\ito E^1$ in unitary gauge,
whereas the five-point ($N\hsm\!=\!5$) graviton scattering amplitude 
has even stronger high-energy cancellations 
$E^{15}\!\!\ito\! E^0$ in unitary and $E^{13}\!\ito E^0$ in Landau gauge.\

%\vspace*{-3mm}
\section{Graviton (Dilaton) Scattering Amplitudes,\\ 
TGRET, and Double Copy}
\label{sec:5}
\vspace*{-1mm}

In this section, we compute the four-point scattering amplitudes of gravitons and of dilatons, 
and explicitly verify the TGRET in Sec.\,\ref{sec:3}.\ 
Then, we further study massive double-copy constructions 
of the 3d graviton scattering amplitudes 
and dilaton scattering amplitudes 
as extensions of the conventional massless double copy\,\cite{Kawai:1985xq}\cite{Bern:2008qj}\cite{Bern:2019prr}.\footnote{%
In the literature there are some works that studied 3d double-copies of three- and two-algebra
gauge theories for the 3d supersymmetric theories\,\cite{other1a-3d-CS},
and gave certain double-copy analyses for the amplitudes with matter fields or with topological
modes in the 3d massive Chern-Simons gauge theory\,\cite{other2a-3d-CS}\cite{2112.08401}.\
The double copy of four-point graviton amplitude in the TMG 
was studied in Refs.\,\cite{CarrilloGonzalez:2021vdf} 
and \cite{Hang:2021oso}, and the five-point double copy
was only verified numerically\,\cite{CarrilloGonzalez:2021vdf}.\
Our present double-copy study differs from the literature 
because we focus on analyzing the high-energy structure of 
the massive graviton scattering amplitudes to uncover 
the mechanism of topological graviton mass generation 
through the TGRET and on constructing the double copy of
the corresponding dilaton amplitudes 
in our new formulation of the WTMG.}
%\cite{foot-3d-other}.\ 

\vs 

The four-point tree-level graviton scattering amplitude 
in Landau gauge contains contributions from
graviton and dilaton exchange in addition to 
the four-graviton contact term, whereas in the unitary gauge 
the dilaton-exchange diagrams are absent and its graviton propagator contains extra terms 
scaling like $1/p^2$.\ 
However, we can prove that the complete four-point graviton amplitude is gauge-independent,
and it takes the same form in both the Landau gauge and unitary gauge:
\beq 
\MM_{\rm L}^{}[4\hP] = \MM_{\rm U}^{}[4\hP]\,,
\eeq 
where the complete four-graviton scattering amplitudes 
are presented in the companion paper\,\cite{Liu:2025wtmg}.\
This is a nontrivial consistency check of 
our WTMG BRST quantization and calculations.\  
Then, we further compute the four-dilaton scattering amplitude and 
explicitly verify the TGRET \eqref{eq:TGRET} 
by making the high-energy expansion:
\begin{align}
& \MM_{\rm L}^{}[4\hP] 
= \(\!\Fr{1}{2}\!\)^{\!4}\!\MM_{\rm L}^{}\hsm [4\phi] +O(\bar s^0)
\nn\\
& =-\frac{\ii\hs\kappaG^2m^2}{\,2048\hs s_\theta^{3}\,}\,\bar s^{\frac{1}{2}}
\big(494c_\theta\!+\!19c_{3\theta}\!-\!c_{5\theta}\big)
\!+\!O(\bar s^0) \,,
\label{eq:tgret4new}
\end{align}
where we use the notation 
$\bar s\!\!=\!\!s/m^2$ and the abbreviations
$(s_x^{},c_x^{})\!=\!(\sin\hsm x,\hs \cos\hsm x)$.\   
Eq.\eqref{eq:tgret4new} explicitly demonstrates 
that in Landau gauge
the substantial high-energy cancellations 
$E^{11}\!\ito\! E^1$ in the graviton scattering amplitude 
are enforced by the TGRET 
through the scalar dilaton scattering amplitude.\  
We have also computed the other four-point scattering amplitudes 
including $\MM[4\hT]$ and $\MM[4h]$ 
and find that they cannot reproduce the 
physical graviton scattering amplitude\,\cite{Liu:2025wtmg}.\  
Hence, we have provided the unique formulation 
of the TGRET \eqref{eq:TGRET} and 
the mechanism of topological graviton mass generation.

\vs 

Next, we couple a real scalar field $\psi$ (with mass $m_s^{}$) 
to the TMG (denoted as TMGS) and 
to the WTMG (denoted as WTMGS).\ 
Then, in the WTMGS theory, we compute 
the four-point scalar scattering amplitudes in Landau gauge 
and in unitary gauge (equivalent to the calculation 
in the TMGS theory),
\beqs 
\begin{align}
\MM_{\rm L}^{}[4\psi]
& =\MM_{\rm L}^{h}[4\psi]+\MM_{\rm L}^{\phi}[4\psi]
+\MM_{\rm L}^{c}[4\psi]\hs,
\label{eq:psi4splitL}
\\
\MM_{\rm U}^{}[4\psi]
& =\MM_{\rm U}^{h}[4\psi]+\MM_{\rm U}^{c}[4\psi]\hs,
\label{eq:psi4splitU}
\end{align}
\eeqs 
where the Landau-gauge amplitude $\MM_{\rm L}^{}$ 
includes contributions from graviton exchange, 
dilaton exchange, and the four-scalar contact term, 
and the unitary-gauge amplitude $\MM_{\rm U}^{}$
contains only the graviton-exchange and contact contributions.\ 
Our explicit calculation demonstrates the equality,
\beq 
\label{eq:MU=ML|4psi}
\MM_{\rm U}[4\psi]=\MM_{\rm L}[4\psi]\hs,
\eeq 
proving that the physical four-scalar amplitude is gauge-independent.\
This provides another nontrivial consistency check on our BRST quantization
for the WTMGS (WTMG) theory.\ Since the four-scalar contact vertex remains the same
in both Landau and unitary gauges, we have 
$\MM_{\rm L}^{c}[4\psi]\!=\!\MM_{\rm U}^{c}[4\psi]\hs$.\ 
We further note that the Landau-gauge graviton propagator $D_h^{\rm{L}}(p)$
vanishes in the massless limit, because it is proportional to the
graviton mass $m$ \cite{Liu:2025wtmg} and this is also clear from Eq.\eqref{eq:landauprop}.\ 
Hence, in the massless graviton limit, Eq.\eqref{eq:MU=ML|4psi} 
gives the following relation:
\beq 
\label{eq:MUh=MLphi|4psi}
\MM_{\rm U}^h[4\psi]\big|_{m=0}\! =\MM_{\rm L}^{\phi}[4\psi]\big|_{m=0}
\!= \MM_{\rm L}^{\phi}[4\psi]\hs,
\eeq 
where the dilaton-exchange amplitude at tree level is independent of graviton mass $m\hs$,
%
%{\small 
\beq
\label{eq:MLphi|4psi} 
\hspace*{-2mm}
\MM_{\rm L}^{\phi}[4\psi]= 
\frac{~\ka^2m_s^2\hs 
\big[(-7\std^2\!+\!24\std\!+\!16)\ctt
\!+\!(7\std^2\!-\!56\std\!-\!16)\big]\,}
{8\hs\std\hs (\std\hsm -\hsm 4)\hs s_{\theta}^2}\hs,
\eeq
%}
% 
%\hspace*{-2.5mm}
where $\std\!=\hsm\!s/m_s^2$.\ 
Hence, Eq.\eqref{eq:MUh=MLphi|4psi} 
shows that in the massless graviton limit, 
the unitary-gauge graviton-exchange contribution 
equals the Landau-gauge dilaton-exchange contribution.\ 
This example explicitly demonstrates the relation \eqref{eq:1h+0phi=0h+1phi}, 
namely, in the massless graviton limit, 
the physical degree of freedom of the massive graviton $\hP$ is 
transmitted to the massless dilaton $\phi\hs$.

\vs 

As Eq.\eqref{eq:scalarEquivN} shows, in the WTMGS theory 
the $N$-point dilaton scattering amplitude and 
physical scalar scattering amplitude are equal 
at the leading order of the high-energy expansion.\  
In the following, we compute the LO four-point 
dilaton scattering amplitude 
and physical scalar scattering amplitude in Landau gauge,
%
%{\small 
\begin{equation}
\hspace*{-3mm}
\MM_0^{}[4\phi]=
\MM_0^{}[4\psi]
=-\frac{\,\ii\hs\kappaG^2m\hs s^{\frac{1}{2}}\,}{\,128\hs s_{\theta}^3\,}\hsm 
\big(494\ct\!+\!19\cttt \!-\!c_{5\theta}^{}\big)\hs .
\label{eq:4phi=4psi-LO}
\end{equation}
%}
%
%\hspace*{-2.5mm}
This explicitly verifies the identity \eqref{eq:scalarEquivN}.

\vs 

Then, we study the double-copy constructions of 
the massive graviton scattering amplitudes and
of the dilaton scattering amplitudes in the WTMGS 
from the gauge-boson scattering amplitudes in the TMYM 
theory and the adjoint-scalar scattering amplitudes 
in the TMYM-Scalar (TMYMS) theory.\ 
These extended double-copy constructions are highly nontrivial
because the massive gauge-boson (graviton) scattering amplitudes 
of the TMYM (TMG) theory do not satisfy 
the mass spectral condition\,\cite{Li:2022rel} 
and differ from the case of the compactified Kaluza-Klein 
(KK) gauge (gravity) theories\,\cite{KK-GRET}\cite{Li:2021yfk}\cite{Li:2022rel}.
  
\vs 

By making the generalized gauge transformation, 
we derive the following four-point gauge boson scattering amplitude,
\begin{equation}
\label{eq:T4-Nhat-Gauge}
\hspace*{-6mm}
\TT[4\AP]  = g^2\hsm 
\(\hsm\frac{\CC_{s}\hs\NN_{s}'}{~s\!-\!m^2~} + \frac{\CC_{t}\hs\NN_t'}{~t\!-\!m^2~}
 + \frac{\CC_{u}\hs\NN_u'}{~u\!-\!m^2~}\hsm\). 
\end{equation}
The numerators $\big(\NN_s',\hs \NN_t',\hs \NN_u'\big)$ 
are derived in the companion paper\,\cite{Liu:2025wtmg}
and they obey the kinematic Jacobi identity
$\NN_{s}'\hsm +\hsm \NN_{t}'\hsm +\hsm \NN_{u}'\!=\!0\hs$.\ 
Using the extended double-copy method
with massive color-kinematics duality
($\hs\CC_j\ito {\NN}_{\!j}^{\hs\prime}$ and $g\ito\kappa/4\hs$), 
we construct the corresponding graviton scattering amplitude,
\begin{equation}
\hspace*{-5mm}
\MM_{\rm{DC}}[4\hP]
=\frac{\,\kappaG^2\hs}{\hs 16\,}\!
\left[\!\frac{({\NN}_s')^2}{\,s\!-\!m^2\,}\!+\!\frac{({\NN}_t')^2}{\,t\!-\!m^2\,}
\!+\!\frac{({\NN}_u')^2}{\,u\!-\!m^2\,}\!\right]. 
\label{eq:massivedc}
\end{equation}
This agrees with the direct calculation of the four-point graviton amplitude,  
whose leading high-energy term is given in Eq.\eqref{eq:tgret4new}.\  

\vs

Next, we compute the four-point scattering amplitude 
of physical adjoint scalars $\Phi^a$ (with mass $m_s^{}$)  
in the TMYM-Scalar (TMYMS) theory.\ We set $m_s^{}\!\!=\!m$ for the double-copy construction.\
% We use the scalar numerator phase convention of 
% the revised companion paper\,\cite{Liu:2025wtmg}.\ 
After making the generalized gauge transformation, we obtain the four-point adjoint-scalar scattering amplitude as follows:
\begin{equation}
\label{eq:T-4Phi-GGT}
\TT[4\Phi] = g^2\hsm
\(\!\frac{\,\CC_{s}\hs\hat\NN_s^{\Phi}\,}{~s\!-\!m^2~} 
\!+\! \frac{\,\CC_{t}\hs\hat\NN_t^{\Phi}\,}{~t\!-\!m^2~}
\!+\! \frac{\,\CC_{u}\hs\hat\NN_u^{\Phi}\,}{~u\!-\!m^2~}\!\) ,
\end{equation}
%
%\hspace*{-3mm}
where the numerators are derived 
in the companion paper\,\cite{Liu:2025wtmg} 
and obey the kinematic Jacobi identity 
{\small $\sum_{\hsm j}\hsm\hat\NN_j^{\Phi}\!=\!0\hs$}.\ 
With these, we use the extended double-copy approach to 
construct the corresponding four-point amplitude of physical scalars ($\psi$)
in the WTMGS theory \eqref{eq:L-WTMGS}:
\begin{equation}
\label{eq:Amp-4phi-DC}
\MM_{\rm{DC}}^{}[4\psi]= \frac{\,\kappaG^2\hs}{\,16\,}\hsm
\left[\hsm \frac{(\hat{\NN}_{s}^{\Phi})^2}{\,s\!-\!m^2\,}
\hsm+ \frac{(\hat{\NN}_{t}^{\Phi})^2}{\,t\!-\!m^2\,}
\!+\! \frac{(\hat{\NN}_{u}^{\Phi})^2}{\,u\!-\!m^2\,} \hsm\right].
\end{equation}
% 
%\hspace*{-4mm}
We have verified that the above double-copy amplitude 
precisely equals the
$4\psi$ amplitude derived by direct Feynman-diagram calculation, 
namely,
\beq 
\label{eq:M[4psi]DC=M[4psi]}
\MM_{\rm{DC}}^{}[4\psi] = \MM [4\psi]\,.
\eeq 
This is a nontrivial double-copy result because this massive double copy holds
only if the adjoint-scalar mass is set equal to the graviton mass, $m_s^{}\!=\!m\hs$.
Moreover, we stress that the correct double-copy amplitude \eqref{eq:Amp-4phi-DC}
is constructed from the exact adjoint-scalar amplitude \eqref{eq:T-4Phi-GGT}
{\it without} high-energy expansion.\

\vs 

Based on the general identity \eqref{eq:scalarEquivN}
and using Eq.\eqref{eq:M[4psi]DC=M[4psi]}, 
we can deduce the LO four-point dilaton scattering amplitude 
$\MM_0[4\phi]$ from the double-copied
physical scalar scattering amplitude $\MM_{\rm{DC}}^{}[4\psi]$ 
at the leading order of
the high-energy expansion:
\beq 
\MM_0[4\phi]= \MM_{0}^{}[4\psi]
= \MM_{\rm{DC},0}^{}[4\psi]\,.
\eeq 
This result is expected because  
the equality \eqref{eq:scalarEquivN} proves that the 
LO dilaton scattering amplitude equals
the LO physical scalar scattering amplitude 
(which is gauge-independent)
and thus can be obtained from the successful 
double-copy construction as shown in Eqs.\eqref{eq:Amp-4phi-DC}
and \eqref{eq:M[4psi]DC=M[4psi]}.\ 
But we note that a double-copy representation
for the full dilaton  amplitudes does not follow from these results,
because the dilaton is an unphysical field in the WTMG theory 
and only its LO amplitudes are guaranteed to match 
the physical scattering amplitudes
through the TGRET \eqref{eq:TGRET} or the identity \eqref{eq:scalarEquivN}.\  

\vs 

We note that in the massless graviton limit the WTMG theory reduces to 
the theory of 3d general relativity coupled to a physical massless dilaton field (denoted as	GRD$_3$) 
and thus can provide a distinct double-copy realization.\ 
In the 3d massless YM theory, the four-point scattering amplitude 
of physical transverse gauge bosons ($\AT^a$) 
obeys the color-kinematics duality 
as we have verified in the companion paper\,\cite{Liu:2025wtmg}.\ 
Using the double-copy method, we construct the four-point 
dilaton scattering amplitude in the GRD$_3\hs$,
\begin{align}
\label{eq:MT-4phi-DC}
%\begin{split}
\MM_{\rm{T}}^{\rm{DC}}[4\phi] &=
\frac{\,\kappaG^2}{\,16\,}\!
\left[\!\frac{\,(\NN_{\rm{T}}^{s})^2\,}{s} \!+\!
\frac{\,(\NN_{\rm{T}}^{t})^2\,}{t} \!+\! \frac{\,(\NN_{\rm{T}}^{u})^2\,}{u} \hsm\right]
\nn\\
&= \frac{\,\kappa^2\hs s~}{64}\big(7\hsm +\hsm\cos\hsm 2\theta)^2\!\csc^2\!\theta \,,
%\end{split}
\end{align}
which agrees with the four-point dilaton scattering amplitude 
in the GRD$_3$ 
as derived by the direct Feynman-diagram calculation.\ 
This shows that in the massless GRD$_3$ 
it is the massless dilaton $\phi$
(rather than the unphysical massless graviton) 
that corresponds to the physical massless gauge boson $\AT^a$ 
in the 3d YM theory through the double-copy construction.\ 

\vs 

Finally, 
we note that the present double-copy analyses are restricted to the explicit three- and four-point constructions, which 
include not only the graviton scattering amplitudes, but also
the scattering amplitudes of the dilatons at leading order 
in the WTMG theory
and of the physical scalars in the WTMGS theory.\ 
But the extensions to the massive double copy 
of higher-point graviton scattering amplitudes 
are highly challenging\footnote{%
For the 3d TMYM and TMG theories, extensions of 3d double-copy
to higher-point scattering amplitudes are much harder 
and highly nontrivial.\
So far the double copy for five-point graviton amplitudes is verified
only numerically at tree level\,\cite{CarrilloGonzalez:2021vdf}.} 
and are worthy of future study.\ 

%\newpage 

\section{Conclusions}
\label{sec:6}

In this Letter, we have investigated the mechanism of 
3d topological mass generation 
in the topologically massive gravity (TMG) 
and studied its profound physical implications.\ 
For this, we established a Topological Graviton Equivalence Theorem (TGRET) in Eq.\eqref{eq:TGRET}
by reformulating the TMG in Weyl-transformed variables 
as defined in Eq.\eqref{eq:wtmg} [which is called the Weyl-transformed TMG (WTMG)].\ 
We constructed the Lorentz-covariant gauge-fixing and performed the BRST quantization of the WTMG.\ 
Using the TGRET, we revealed the hidden scalar structure of the massive graviton and demonstrated that, 
in the high-energy limit, the UV behavior of the physical graviton scattering amplitudes 
is governed by the corresponding dilaton scattering amplitudes.\ 
This provides an $S$-matrix realization of 
the topological graviton mass generation 
and offers a general resolution for the puzzling 
large high-energy cancellations 
in the Chern-Simons graviton scattering amplitudes.\ 
In particular, the TGRET predicts a strong suppression of the ultraviolet energy growth 
for general $N$-point graviton scattering amplitudes ($N\!\!\geqq\!4$), 
with the cancellation power increasing linearly with $N$, 
as shown in Eqs.\eqref{eq:pcGraviton}-\eqref{eq:pcDilaton} and Eq.\eqref{eq:cancellationN}.\ 
With these, we predicted that the five-point ($N\hsm\!=\! 5$) 
graviton scattering amplitude has even stronger 
high-energy cancellations than those 
of the four-point graviton scattering amplitude, namely, 
$E^{15}\!\ito\hsm E^0$ in unitary gauge
and $E^{13}\!\ito E^0$ in Landau gauge.\

\vspace*{1mm}

We have further verified the TGRET by explicitly computing 
the four-point graviton scattering amplitude 
and dilaton scattering amplitude.\ 
We demonstrated that the striking high-energy cancellations, 
including the cancellation behaviors $E^{11}\!\hsm\ito E^1$ 
in Landau gauge and $E^{12}\ito E^1$ in unitary gauge, 
are controlled by the corresponding 
scalar dilaton scattering amplitude.\
The equality between the physical graviton scattering amplitudes 
obtained in different gauges provides a nontrivial 
consistency test of the BRST quantization.\ 
We have further shown that the massive double-copy construction 
reproduces the physical graviton scattering amplitude 
and determines the leading-order dilaton amplitude 
in the high-energy limit 
(from the double-copied physical scalar scattering amplitude 
in the WTMGS).\ 
These findings establish a new connection among 
topological mass generation, equivalence theorems, 
and double-copy structures in 3d gravity.\ 
A systematic expansion of this Letter is presented 
in the companion long paper\,\cite{Liu:2025wtmg}.

\section*{Acknowledgements}
\vspace*{-2mm}
\noindent 
This research was supported in part by the National Natural Science Foundation of China (NSFC)
under Grants No.\,12435005 and No.\ 12175136,
by Shenzhen Science and Technology Innovation Program 
(under Grant No.\,JCYJ20240813150911015),
by the State Key Laboratory of Dark Matter Physics,
by the Key Laboratory for Particle Astrophysics and Cosmology (MOE), 
and by the Shanghai Key Laboratory for Particle Physics and Cosmology.\
%
% We thank Henry Tye, Mariana Carrillo Gonz\'{a}lez, and Justinas Rumbutis for discussions.\

\end{document}